\documentclass[pdflatex,iicol,sn-mathphys-num]{sn-jnl}
\usepackage[fleqn]{amsmath}
\usepackage{amssymb,bm,graphicx,booktabs}
\usepackage{microtype,xurl,xcolor,etoolbox}
\makeatletter
\patchcmd{\@maketitle}{Corresponding author(s). E-mail(s):}{Corresponding author:}
 {}{\PackageError{epjb-layout}{Correspondence label patch failed}{Check the journal template}}
\makeatother
\hypersetup{hidelinks,pdftitle={Capacitance-controlled dielectric dephasing in topological-insulator films},pdfauthor={Z. YUE}}
\newcommand{\dd}{\mathrm d}
\newcommand{\ii}{\mathrm i}
\newcommand{\eps}{\epsilon}
\newcommand{\sech}{\operatorname{sech}}
\begin{document}
\title[Capacitance-controlled dielectric dephasing]{Capacitance-controlled dielectric dephasing in topological-insulator films}
\author*{\fnm{Z.} \sur{YUE}}\email{zyphysics98@gmail.com}
\affil{\orgdiv{Fundamental Sciences},
\orgname{Hainan Bielefeld University of Applied Sciences (BiUH)},
\orgaddress{\city{Danzhou}, \state{Hainan}, \country{China}}}
\abstract{Dielectric fluctuations in an insulating film can dephase its conducting
surfaces without particle transfer into the bulk. We derive a
source-resolved screened interaction and use the established closed-path
Cooperon framework to isolate this channel. For symmetric surfaces with
large conductance, a thin film with a fixed-rate Debye response yields a
low-temperature $T^2\ln(1/T)$ contribution with an absolute coefficient
controlled by film, gate, and electronic capacitances. Its leading-log
amplitude is nonmonotonic in thickness and is suppressed by closer ideal
gates at fixed electronic and material parameters. We also obtain the
energy-averaged, first-order weak-field magnetoconductivity contribution,
retaining the magnetic-field dependence of the noise filter itself.
Independent matrix, mode, and heat-kernel calculations verify these
conditional predictions. An application to a published gated
topological-insulator geometry illustrates the separate limitations from
low conductance and unknown dielectric spectra; it is not a fit to the
reported anomalous exponent. The results connect dielectric response to
geometry-dependent coherence observables while distinguishing controlled
diffusive predictions from material-specific extrapolations.}
\keywords{Dephasing, topological-insulator films, dielectric fluctuations,
mesoscopic transport, magnetoconductivity}
\maketitle
\allowdisplaybreaks[0]

\section{Introduction}
\begin{figure*}[t]
 \centering
 \includegraphics[width=\textwidth]{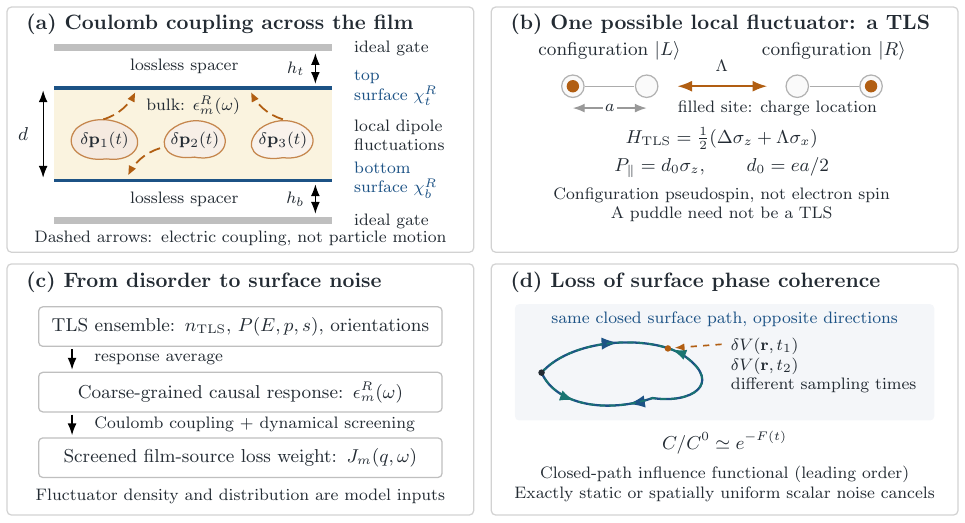}
 \caption{Physical picture of Coulomb-mediated dielectric dephasing.
 (a) A polarizable insulating film between two conducting surfaces.
 Shaded patches represent localized polarizable regions, with dipole
 fluctuations $\delta\bm p_i(t)$. Orange dashed arrows indicate Coulomb
 coupling to the surfaces, not particle motion or calculated field lines.
 Ideal gates modify the electrostatic boundary conditions. Patch shapes,
 positions, sizes, and counts are schematic, not measured.
 (b) One possible microscopic realization: two low-energy charge
 configurations form a dipolar TLS. Here $\Delta$ is their energy
 asymmetry and $\Lambda$ the tunneling parameter in the stated
 Hamiltonian convention. Filled circles mark the same charge in the two
 configurations; the site separation is $a$. In this single-charge model,
 $P_{\parallel}$ is the dipole along the displacement axis measured from
 the midpoint, with $d_0=ea/2$.
 The Pauli matrices label a configuration pseudospin, not real electron
 spin; a charge puddle is not generically a single TLS.
 (c) An assumed ensemble enters the causal dielectric response, which
 together with electronic and geometric screening determines the
 film-source dissipative spectral weight $J_m$; thermal and Pauli weights are
 included when constructing $F(t)$.
 (d) Solid blue and dashed teal paths represent opposite traversals of
 the same closed surface loop. The orange dashed arrow indicates coupling
 to the fluctuating potential sampled at different times. These
 fluctuations modify the paths' relative phase and reduce interference
 after noise and path averaging. The quantum
 calculation uses the Pauli-blocked closed-path functional; exactly
 static or spatially uniform scalar perturbations cancel.
 Drawing code was prepared with OpenAI Codex assistance}
 \label{fig:mechanism}
\end{figure*}

Weak antilocalization probes the phase coherence of diffusive electrons
\cite{HLN1980,LeeRamakrishnan1985}. In a conventional two-dimensional metal,
small-energy-transfer electron interactions yield an approximately
linear-in-temperature dephasing rate, with logarithmic corrections
\cite{AAK1982}. In dual-gated $(\mathrm{Bi}_{1-x}\mathrm{Sb}_x)_2\mathrm{Te}_3$
films, Liao \emph{et al.}\ observed sublinear dephasing fields with exponents
approximately $0.45$--$0.60$ in a surface-dominated regime
\cite{Liao2017}. Their interpretation emphasized coupling to localized
charge puddles through tunneling and hopping, and also identified Coulomb
coupling as a possible additional channel. The latter is the subject here;
Fig.~\ref{fig:mechanism} summarizes its physical picture.

Charge inhomogeneity near compensation is supported by theoretical,
scanning-probe, and optical studies
\cite{Skinner2012,Beidenkopf2011,Borgwardt2016}.
Its connection to a measured coherence time is nevertheless not unique.
Later work found spatial variations and low-temperature saturation of
coherence \cite{Banerjee2018,Islam2019}. Shi \emph{et al.}\ demonstrated the
importance of higher-order magnetoconductivity corrections and discussed
effective two-level systems (TLS), including tunneling and Coulomb coupling
to puddles \cite{Shi2023}. Consequently a lowest-order
Hikami--Larkin--Nagaoka fit and a fractional exponent do not by themselves
fix the fluctuator spectrum.

The tools used below have established foundations. Dephasing by fluctuating
electric fields has a long history \cite{VolkerKopietz2000}. Pauli-blocked
closed-path influence functionals and their self-energy/vertex structure
were developed in Refs.~\cite{Marquardt2007I,VonDelft2007II}; coupled-surface
Coulomb physics in topological-insulator films was studied in
Ref.~\cite{Konig2013}; resonant and relaxational TLS mechanisms are also
well known \cite{Anderson1972,Phillips1972,Afonin2002}.
The specific question is how geometric and electronic capacitances select
the part of film noise that reaches a surface Cooperon. We answer it first
in a symmetric, high-conductance benchmark: dynamical screening produces
a calculable $T^2\ln(1/T)$ coefficient, a thickness crossover, and an
ideal-gate suppression trend. We then connect the screened sources to a
first-order, energy-averaged magnetoconductivity without replacing magnetic
closed paths by zero-field paths. The general construction also supplies
an arbitrary-loss source partition and a distinction between potential
corrections and loss sensitivity. The charge modes, TLS mechanism, and
influence-functional method provide the established basis for the
geometry-dependent noise transfer and observable benchmarks developed here.
Detailed derivations,
parameter provenance, and numerical verification are given in the
Supplementary Material, available as a separate file on the arXiv abstract page.

The microscopic motivation in Fig.~\ref{fig:mechanism} should be
distinguished from the coarse-grained response model. Charge puddles are regions
of local carrier accumulation in a disordered potential
\cite{Skinner2012,Liao2017}; they need not be individual TLS.
Time-dependent charge rearrangements can produce dielectric fluctuations
that couple to the surfaces through a screened scalar potential, without
surface--bulk particle transfer. Opposite traversals of a closed surface
path sample this potential at different times, producing a fluctuating
relative phase. This mechanism requires neither electron spin flips nor
magnetic disorder. The local dielectric response used here coarse-grains
the fluctuators; it does not determine their microscopic number or spatial
distribution in the reference sample.

\section{Model and screened sources}
We use $\hbar=k_{\rm B}=1$ in analytical formulas and Gaussian electrostatic
units; thus $e^2$ corresponds to $e_{\rm SI}^2/(4\pi\epsilon_0)$ when
restoring SI units. The potential $V$ coupling to electron density is a
potential \emph{energy}. The retarded Fourier convention is $e^{-\ii\omega t}$.
The bulk film has thickness $d$ and a local isotropic dielectric function
$\eps_m^R=\eps_m'+\ii\eps_m''$, with $\eps_m''\geq0$ for $\omega>0$.
There is no intersurface particle transfer. The two surfaces remain coupled
electrostatically and have diffusive density responses
\begin{equation}
 \chi_i^R=-\nu_i f_i,\qquad
 f_i=\frac{D_iq^2}{D_iq^2-\ii\omega},\quad i=t,b.
 \label{eq:chi}
\end{equation}
This response assumes $q\ell_i\ll1$ and $\omega\tau_{{\rm tr},i}\ll1$.
The surrounding layers are lossless in the numerical examples. Loss in
these layers could be included as additional sources.

Let $Y_t(q,\omega)$ and $Y_b(q,\omega)$ be the input dielectric loads above
and below the film. Laplace's equation gives
\begin{align}
 &\bm V^R=\frac{4\pi e^2}{q}\bm M^{-1},\\
 &\bm M=\begin{pmatrix}
 Y_t+\eps_m^R\coth qd&-\eps_m^R\operatorname{csch}qd\\
 -\eps_m^R\operatorname{csch}qd&Y_b+\eps_m^R\coth qd
 \end{pmatrix}.\label{eq:M}
\end{align}
For an isotropic layer $(\eps,h)$ backed by a load $Y_L$,
\begin{equation}
 Y_{\rm in}=\eps\frac{Y_L+\eps\tanh(qh)}{\eps+Y_L\tanh(qh)}.
 \label{eq:load}
\end{equation}
A grounded ideal metal is the limit $Y_L\to\infty$.
This is exact quasistatic electrostatics for planar, local scalar media;
it does not include finite gate resistance, tensor dielectric response,
or electromagnetic retardation.

With $K_i=4\pi e^2\nu_i$ define
\begin{equation}
 \begin{aligned}[b]
 &\bm A=q\bm M+\operatorname{diag}(K_tf_t,K_bf_b),\\
 &\bm W^R=4\pi e^2\bm A^{-1}.
 \end{aligned}
 \label{eq:A}
\end{equation}
For real exterior loads, the inverse-matrix identity gives the positive
source decomposition
\begin{align}
 &-\Im\bm W^R=4\pi e^2\bm A^{-1}(\bm L_m+\bm L_s)
                        \bm A^{-1\dagger},\label{eq:source}\\
 &\bm L_m=q\eps_m''\bm K_m,\nonumber\\
 &\bm K_m=\begin{pmatrix}\coth qd&-\operatorname{csch}qd\\
 -\operatorname{csch}qd&\coth qd\end{pmatrix},\label{eq:Km}\\
 &(L_s)_{ii}=K_i\frac{D_iq^2\omega}{(D_iq^2)^2+\omega^2}.
 \label{eq:Ls}
\end{align}
Here $\Im\bm W=(\bm W-\bm W^\dagger)/(2\ii)$.
The eigenvalues of $\bm K_m$ are $\tanh(qd/2)$ and $\coth(qd/2)$.
Equation~\eqref{eq:source} is exact within this response model even at finite
film loss, provided the \emph{complex} $\bm A$ is used in both terms.
Let $J_m$ and $J_s$ denote its top-surface diagonal contributions.
They share the same screened propagators. Counting the TLS response in
$\eps_m$ and then adding separately screened TLS noise would count the
same dissipation twice. The interpretation as independent thermal sources
also assumes the absence of irreducible mixed surface--TLS response
vertices; strong backaction needs a microscopic coupled calculation.

\section{Potential corrections and loss sensitivity}
\begin{figure}[t]
 \includegraphics[width=\columnwidth]{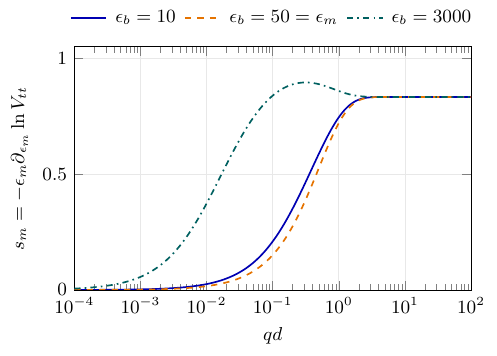}
 \caption{Bare electrostatic sensitivity to the film permittivity,
 evaluated from Eq.~\eqref{eq:sensitivity} for $\eps_t=10$ and
 $\eps_m=50$. Although $V_{tt}/V_0=1$ at the matched point
 $\eps_b=\eps_m$, the differential loss sensitivity remains nonzero.
 A high-permittivity substrate shifts appreciable sensitivity to smaller
 $qd$. Plotting code was prepared with OpenAI Codex assistance}
 \label{fig:sensitivity}
\end{figure}

For real, constant exterior permittivities, set $Y_t=\eps_t$,
$Y_b=\eps_b$, $x=qd$, and $z=\tanh x$. Direct inversion yields
\begin{equation}
 V_{tt}=\frac{4\pi e^2}{q}
 \frac{\eps_m+\eps_b z}
 {\eps_m(\eps_t+\eps_b)+(\eps_t\eps_b+\eps_m^2)z}.
 \label{eq:bare}
\end{equation}
Writing $V_0=4\pi e^2/[q(\eps_t+\eps_b)]$ gives
\begin{equation}
 \frac{V_{tt}}{V_0}=\frac{1+bz}{1+az},\quad
 b=\frac{\eps_b}{\eps_m},\quad
 a=\frac{\eps_t\eps_b+\eps_m^2}{\eps_m(\eps_t+\eps_b)}.
 \label{eq:bare-ratio}
\end{equation}
The leading correction is $(b-a)x$, with expansion control requiring
$x\ll1$ and $ax\ll1$. Its cancellation at $\eps_b=\eps_m$ does not imply
insensitivity to changing the film permittivity. The relevant logarithmic
sensitivity is instead
\begin{align}
 s_m&=-\eps_m\frac{\partial\ln V_{tt}}{\partial\eps_m}\nonumber\\
 &=\frac{\eps_m z(\eps_m^2+\eps_b^2+2\eps_m\eps_b z)}
 {(\eps_m+\eps_bz)
 [\eps_m(\eps_t+\eps_b)+(\eps_t\eps_b+\eps_m^2)z]}.
 \label{eq:sensitivity}
\end{align}
It is positive for positive permittivities, and obeys
\begin{equation}
 s_m=x\frac{\eps_b^2+\eps_m^2}{\eps_m(\eps_t+\eps_b)}+O(x^2).
 \label{eq:sensitivity-thin}
\end{equation}
At high contrast, using this linear sensitivity requires both $ax\ll1$
and $bx\ll1$, in addition to $x\ll1$.
At weak loss, $-\Im V_{tt}/V_{tt}=s_m\tan\delta_m$ to leading order,
where $\tan\delta_m=\eps_m''/\eps_m'$ and the denominator is evaluated
at real $\eps_m$. Thus high dielectric mismatch can enhance sensitivity
despite small $qd$. This statement concerns the bare electrostatic
interaction; electronic screening and path averaging still have to be
included through Eqs.~\eqref{eq:A} and \eqref{eq:finiteF}.
Figure~\ref{fig:sensitivity} illustrates the contrast dependence.

\section{Finite-time dephasing and spectral diagnostics}
For the return Cooperon, the leading influence functional is
$C(0,t)\simeq C^0(0,t)e^{-F(t)}$, with $F=-C^1/C^0$ at first order.
The established Pauli-blocked closed-path construction
\cite{Marquardt2007I,VonDelft2007II} gives
\begin{equation}
 \begin{aligned}[b]
 &F_a(t)=\int\frac{\dd^2q}{(2\pi)^2}\int\frac{\dd\omega}{2\pi}\\
 &\qquad\times J_a(q,\omega)R_T(\omega)\mathcal K(q,\omega;t),
 \end{aligned}
 \label{eq:finiteF}
\end{equation}
where $a=m,s$ and $R_T=\coth(\omega/2T)-\tanh(\omega/2T)=2/\sinh(\omega/T)$
is for a quasiparticle at the Fermi energy. Thermal averaging over the
electron energy is needed for a quantitative conductivity prediction.
The closed-walk factor $P(q,u)=e^{-D_tq^2u(1-u/t)}$ leads to
\begin{align}
 \mathcal K&=\int_{-t/2}^{t/2}\dd t_3\dd t_4\,
 \cos[\omega(t_3-t_4)]\nonumber\\
 &\quad\times[P(q,|t_3-t_4|)-P(q,|t_3+t_4|)]\nonumber\\
 &=2\int_0^t\dd u\,P(q,u)\biggl[(t-u)\cos\omega u\nonumber\\
 &\hspace{5em}-\frac{\sin[\omega(t-u)]}{\omega}\biggr].
 \label{eq:kernel}
\end{align}
The two terms are the self-energy and vertex contributions. Their
combination is a path-averaged squared phase amplitude and is nonnegative.
It vanishes at both $q=0$ and $\omega=0$. In particular, a spatially
uniform or exactly static scalar perturbation cannot dephase a
time-reversed path pair. These cancellations hold before integration.

At fixed nonzero $q,\omega$ the long-time limit is
\begin{equation}
 \frac{\mathcal K}{2t}\longrightarrow
 C_t(q,\omega)=\frac{D_tq^2}{(D_tq^2)^2+\omega^2}.
 \label{eq:longtime}
\end{equation}
This limit is nonuniform near $q=0$ and $\omega=0$ and must not be
interchanged indiscriminately with the infrared integrals. For any selected
positive weighting $H(q,\omega)$, define
\begin{align}
 &\mathcal R_H(\omega)=
 \frac{\int_0^{q_{\max}}\dd q\,qH J_m}
      {\int_0^{q_{\max}}\dd q\,qH J_s},\label{eq:R}\\
 &\mathcal G_H^{(0)}=\eps_m'
 \frac{\int\dd q\,qHq[\bm A_0^{-1}\bm K_m\bm A_0^{-1\dagger}]_{tt}}
      {\int\dd q\,qH[\bm A_0^{-1}\bm L_s\bm A_0^{-1\dagger}]_{tt}}.
 \label{eq:G}
\end{align}
Here $\bm A_0$ is evaluated with zero film loss.
Then $\mathcal R_H=\tan\delta_m\mathcal G_H^{(0)}+O(\tan^2\delta_m)$.
The first upward finite-loss crossover is determined by $\mathcal R_H=1$
using the complex matrix, rather than extrapolating this derivative.
At very large loss the ratio can be nonmonotone; this crossing is not a
claim of dominance at every larger loss.
With $H=C_t$ this is a long-time \emph{spectral} comparison. With
$H=\mathcal K$ it compares the frequency-resolved contributions to $F(t)$.
Although the same $H$ occurs in both integrals, it does not cancel their
different momentum weights. Only a common overall normalization cancels.

If $\mathcal R_{\mathcal K}(\omega;t)<1$ at every contributing frequency,
positivity implies $F_m(t)<F_s(t)$. A comparison using $C_t$ over a selected
band is insufficient for this conclusion. Conversely, film dominance of
the integrated $F$ does not require film dominance at every frequency.
Within this leading-cumulant, Fermi-level model, a diagnostic coherence
time is defined by $F_m(\tau_\phi,T)+F_s(\tau_\phi,T)=1$, using the full
causal response. It need not coincide with a time extracted from an HLN fit.

\section{A causal fluctuator response}
The source partition does not require a particular microscopic dielectric
model. A possible realization is an ensemble of independent dipolar TLS
with splitting $E=(\Delta^2+\Lambda^2)^{1/2}$ and
$p=\Lambda^2/E^2$. In the localized-configuration basis,
$H_{\rm TLS}=(\Delta\sigma_z+\Lambda\sigma_x)/2$; the pseudospin
distinguishes two charge configurations, not two real-spin states
[Fig.~\ref{fig:mechanism}(b)]. Averaging their causal responses over a
specified parameter distribution and orientations gives the macroscopic
polarizability. This response average is distinct from the noise and
diffusive-path averages entering the coherence functional.
With signs $s=\operatorname{sgn}\Delta=\pm1$, a normalized
glass measure is
\begin{align}
 &P(E,p,s)=\frac{1}{2E^*Z_p p\sqrt{1-p}},\nonumber\\
 &Z_p=2\operatorname{artanh}\sqrt{1-p_{\min}},
 \label{eq:glass}
\end{align}
on $0<E<E^*$, $p_{\min}<p<1$. This is a phenomenological model, not a
derived distribution for the target film. The total number density
$n_{\rm TLS}$ is independent of this normalized measure; neither it nor
a one-to-one correspondence between TLS and puddles is inferred here.
For a physical dipole magnitude
$d_0$ and orientation factor $\xi$, write $C_0=n_{\rm TLS}d_0^2\xi/E^*$.
The retarded electric polarizabilities per unit volume, with nonnegative
absorptive parts at positive frequency, are
\begin{align}
 &\alpha_{\rm res}^R=C_0\langle p\rangle
 \int_0^{E^*}\dd E\frac{2E\tanh(E/2T)}{E^2-(\omega+\ii0)^2},\label{eq:res}\\
 &\alpha_{\rm rel}^R=C_0\int_0^{E^*}\frac{\dd E}{T}
 \sech^2\frac{E}{2T}\,I_p\left(\frac{\omega}{\Gamma_0(E,T)}\right),\label{eq:rel}\\
 &I_p(x)=\frac1{Z_p}\int_{p_{\min}}^1\frac{\sqrt{1-p}\,\dd p}{p-\ii x}.
 \label{eq:Ip}
\end{align}
Equation~\eqref{eq:rel} assumes Markov population relaxation
$\Gamma_1=p\Gamma_0$, valid at frequencies small compared with the bath
quantum scale. In Gaussian units $\delta\eps=4\pi\alpha$.
Resonant absorption obeys $\alpha_{\rm res}''=\pi C_0\langle p\rangle
\tanh(\omega/2T)$ inside the splitting band. Relaxational loss has an
approximate plateau only when $p_{\min}\Gamma_0\ll\omega\ll\Gamma_0$.
Neither a low-frequency constant loss nor a fractional temperature law can
be continued beyond its rate window.

For a localized passive response without a dc pole, causality gives
\begin{equation}
 \Delta\eps_{\rm TLS}'(0)=\frac2\pi
 \int_0^\infty\eps_{\rm TLS}''(\omega)\dd\ln\omega.
 \label{eq:KK}
\end{equation}
If a specified source-dominance requirement imposes a minimum loss
$\eps_{\rm req}''(\omega)$ throughout a band $B$, then necessarily
\begin{equation}
 \Delta\eps_{\rm TLS}'(0)\geq
 \frac2\pi\int_B\eps_{\rm req}''(\omega)\dd\ln\omega.
 \label{eq:KKbound}
\end{equation}
In the weak-loss spectral comparison this is
$\eps_{\rm req}''=\eps_m'(\omega)/\mathcal G_H^{(0)}(\omega)$.
The real frequency-dependent response must be specified consistently.
There is no universal bound $\int\tan\delta\,\dd\ln\omega<\pi/2$:
the finite-frequency denominator $\eps_m'(\omega)$ is not in general
$\eps_m'(0)$. A constant-real-permittivity scan is useful for sensitivity
analysis but is not by itself a globally causal TLS spectrum.

\section{Controlled capacitance and temperature scaling}
\label{sec:controlled}
We now separate a controlled theoretical benchmark from the experimental
reference geometry. Take identical surfaces with $D_t=D_b=D$,
$\nu_t=\nu_b=\nu$, $K=4\pi e^2\nu$, and
$g=2\pi\nu D\gg1$. Identical lossless dielectric spacers of thickness
$h$ and permittivity $\eps_g$ terminate in ideal grounded gates.
The film has
\begin{equation}
 \eps_m^R(\omega)=\eps_\infty+
 \frac{\Delta\eps}{1-\ii\omega/\Gamma},\qquad
 \eps_s=\eps_\infty+\Delta\eps.
 \label{eq:controlled-Debye}
\end{equation}
Here $\Delta\eps>0$ and all parameters, including $\Gamma$, are
temperature independent. This assumption defines a relaxational benchmark,
not a generic temperature dependence of a TLS ensemble.

In the symmetric/antisymmetric charge basis, the eigenvalues of $\bm A$
and the top-surface film spectra are
\begin{align}
 &\begin{aligned}[b]
 &A_\pm=\eps_gq\coth(qh)+q\eps_m^R h_\pm+Kf,\\
 &h_+=\tanh(qd/2),\qquad h_-=\coth(qd/2),
 \end{aligned}
 \label{eq:mode-response}\\
 &J_{m,\pm}=\frac{2\pi e^2q\eps_m''h_\pm}{|A_\pm|^2}.
 \label{eq:modes}
\end{align}
The projection onto one physical surface supplies a factor $1/2$.
For $q<Q$, $Qd,Qh\ll1$, and $T\ll\Gamma$, the antisymmetric inverse
response is $A_-\simeq C+Kf$, where
\begin{equation}
 \begin{aligned}[b]
 &c_g=\frac{\eps_g}{h},\qquad C=c_g+\frac{2\eps_s}{d},\\
 &B_c=K+C,\qquad r=\frac{C}{B_c}.
 \end{aligned}
 \label{eq:capacities}
\end{equation}
The quantities $c_g$, $C$, and $B_c$ have dimensions of inverse length
and are proportional to capacitances per area in Gaussian units;
$r$ is dimensionless. Keeping $f$ dynamical is
essential: $|C+Kf|^2=[B_c^2a^2+C^2\omega^2]/(a^2+\omega^2)$,
where $a=Dq^2$. The momentum integral for the Fermi-level long-time
film coefficient therefore gives
\begin{align}
 \gamma_{m,-}^{(0)}={}&
 \frac{e^2\Delta\eps}{\pi D\Gamma d B_c^2}
 \int_0^\infty\dd\omega\,\omega R_T(\omega)\nonumber\\
 &\times
 \ln\!\left[1+\left(\frac{DQ^2}{r\omega}\right)^2\right].
 \label{eq:rate-exactq}
\end{align}
No ad hoc infrared cutoff is needed. Setting $f=1$ would replace the
screening scale $r\omega$ by $\omega$ and miss its capacitance dependence;
dropping $C$ from the dynamical denominator altogether would instead
create a spurious infrared divergence. For $rT\ll DQ^2$,
\begin{align}
 \gamma_{m,-}^{(0)}={}&
 \frac{\pi e^2\Delta\eps\,d\,T^2}
 {D\Gamma[(K+c_g)d+2\eps_s]^2}\nonumber\\[-2pt]
 &\times\left[\ln\frac{DQ^2}{rT}-c_F
 +O\!\left(\frac{r^2T^2}{D^2Q^4}\right)\right],
 \label{eq:T2log}\\
 c_F={}&1-\gamma_E+\frac{\ln2}{3}
          +\frac{\zeta'(2)}{\zeta(2)}\simeq0.08387.\nonumber
\end{align}
The prefactor can also be written as
\begin{equation*}
 \frac{\pi}{4g}\frac{\Delta\eps}{\eps_s}\frac{T^2}{\Gamma}
 \frac{K}{B_c}\frac{2\eps_s}{dB_c},
\end{equation*}
which makes the large-$g$ suppression explicit.
This is a source-resolved coefficient, not the total inverse coherence
time or a fitted weak-antilocalization parameter.
Writing $L=\ln[DQ^2/(rT)]-c_F$, its leading-log effective exponent at
fixed parameters is
$\dd\ln\gamma_{m,-}^{(0)}/\dd\ln T=2-1/L$.
Thus this particular fixed-rate model is superlinear in its controlled
large-$L$ window. A sublinear film contribution would require a different
spectrum, temperature-dependent material parameters, or a different
regime; it is not obtained merely by changing the capacitance prefactor.

\begin{figure*}[t]
 \includegraphics[width=.94\textwidth]{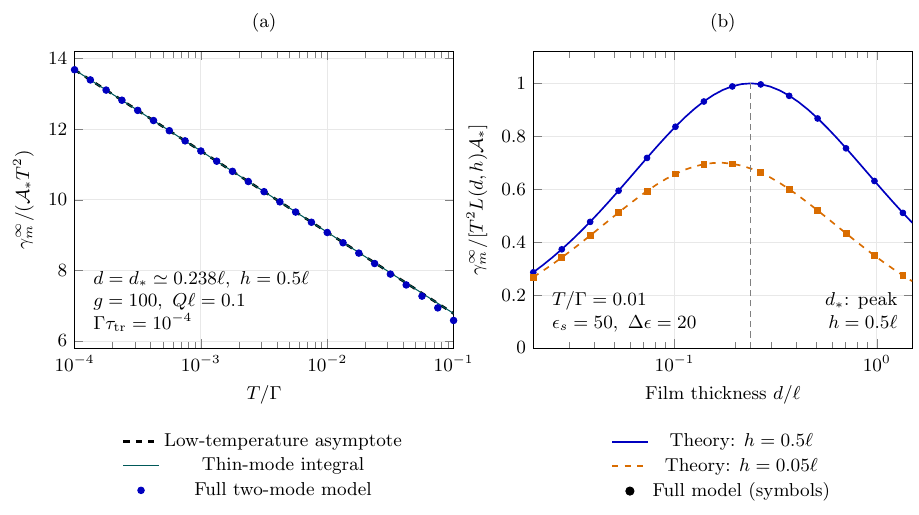}
 \caption{Controlled synthetic benchmark for dielectric dephasing.
 (a) Full causal mode calculation compared with the low-temperature
 expression at fixed $\Gamma$. (b) Thickness and gate dependence of the
 leading-log coefficient; circles and squares correspond to
 $h/\ell=0.5$ and $0.05$, respectively. Model parameters are specified in
 Supplementary Sec.~S10; no experimental data are fitted.
 Here $\mathcal A_*$ is the coefficient of $T^2L$ in
 Eq.~\eqref{eq:T2log} at $h/\ell=0.5$ and
 $d/\ell=100/420$; $L(d,h)=\ln[DQ^2/(rT)]-c_F$.
 The capacitance-matching maximum concerns the logarithmic coefficient,
 not an exact maximum of the finite-time coherence loss.
 Plotting code was prepared with OpenAI Codex assistance}
 \label{fig:controlled}
\end{figure*}

The coefficient of the logarithm grows as $d$ for
$(K+c_g)d\ll2\eps_s$, falls as $1/d$ on the opposite side, and peaks at
\begin{equation}
 d_* = \frac{2\eps_s}{K+c_g}.
 \label{eq:dstar}
\end{equation}
The full logarithm shifts this maximum by relative $O(1/L)$ for
$L\gg1$; $d_*$ is not an exact maximum of $F(t)$.
Closer ideal gates increase $c_g$ and suppress both the amplitude and the
logarithmic factor at fixed electronic and film parameters. This concerns
noiseless electrostatic screening, distinct from decoherence generated by
a dissipative gate \cite{Guinea2005}.
Figure~\ref{fig:controlled} compares the analytic result with the full
complex-response calculation and shows the thickness dependence.

The conditions are $1/g,Q\ell,T\tau_{\rm tr},T/\Gamma\ll1$,
small geometric corrections, and $1\ll L\ll g$ if fixed transport
parameters are used. Antisymmetric-mode dominance is guaranteed when
$(Qd)^2/[4(K/B_c)^2L]\ll1$; Supplementary Sec.~S10 derives a bound on the symmetric
source. Approximating $F_m(t)/t$ by this long-time coefficient requires
$Tt\gg1$ and $rTt\gg1$, not just convergence of a frequency quadrature.
The result describes the specified diffusive sector $q<Q$.
If the omitted ultraviolet response is regular at small frequency, it
adds nonlogarithmic $T^2$ terms, leaving the infrared logarithmic
coefficient unchanged. No such regularity is assumed for an unspecified
real material. A thickness scan also requires negligible intersurface
tunneling and hybridization throughout its range, and must not silently
vary the surface density or the dielectric spectrum. For a particular TI,
the accessible thickness interval may not contain $d_*$.
Supplementary Sec.~S10 tests the formula against full complex response
and finite-time calculations. In particular, this conditional
$T^2\ln(1/T)$ law neither explains the observed sublinear exponent nor
excludes other spectra producing different laws.

\section{A first-order magnetoconductivity prediction}
\label{sec:magnetic}
A coherence functional is not itself the measured conductivity. Here we
give an explicit observable in the controlled regime of a weak additional
interaction correction to a specified, independent Markov Cooperon decay
$\gamma_0>0$. This baseline is not also included in $J_m+J_s$.
Restoring SI units for the magnetic field and conductivity prefactors,
let $e_{\rm SI}>0$ be the elementary charge. For a perpendicular field
define $\Omega=2e_{\rm SI}D|B|/\hbar$ and
\begin{equation}
 H_B(t)=\frac{\Omega t}{\sinh(\Omega t)}.
\end{equation}
The normalized magnetic heat-kernel product with two density insertions
gives the displacement factor
\begin{align}
 P_B(q,u;t)&=\exp\!\biggl\{-\frac{Dq^2}{\Omega}\nonumber\\
 &\quad\times\frac{\sinh(\Omega u)\sinh[\Omega(t-u)]}{\sinh(\Omega t)}\biggr\}.
 \label{eq:PB}
\end{align}
Its $B\to0$ limit is precisely the closed-walk factor in
Eq.~\eqref{eq:kernel}. Replace $P$ by $P_B$ there to obtain
$\mathcal K_B$, and define $\bar F_B$ by Eq.~\eqref{eq:finiteF} with
\begin{equation}
 \bar R_T(\omega)=\frac{\omega}{2T}
                  \operatorname{csch}^2\frac{\omega}{2T}.
 \label{eq:energyaverage}
\end{equation}
This energy average is legitimate at first order. It does not equate an
average exponential to the exponential of its average.
The transport parameters are taken constant across the thermal energy
window, and field-induced changes of the dielectric response and density
screening are neglected in this weak-field model.

Introduce a formal parameter $\lambda$ multiplying the noise insertion
while keeping its specified screened spectrum fixed. For one symplectic
Cooperon channel, with the convention $\alpha=+1/2$ for weak
antilocalization, the interference contribution is
\begin{align}
 &\Delta\sigma(B;\lambda)=\mathcal A_\sigma
 \int_0^\infty\frac{\dd t}{t}e^{-\gamma_0t}
 \big\{H_B(t)-1\nonumber\\
 &\quad-\lambda[H_B(t)\bar F_B(t)-\bar F_0(t)]\big\}
 +O(\lambda^2),\label{eq:MC}\\
 &\mathcal A_\sigma=\frac{\alpha e_{\rm SI}^2}{2\pi^2\hbar},\qquad
 \Delta\sigma(B)=\sigma(B)-\sigma(0).\nonumber
\end{align}
For two independent identical surface Cooperons the contributions add;
unequal surfaces require their respective diffusion constants and kernels.
At $\lambda=0$, the dimensionless integral is
$\ln[\gamma_0/(2\Omega)]-\psi[1/2+\gamma_0/(2\Omega)]$,
recovering the negative conventional WAL magnetoconductivity with
$B_\phi=\hbar\gamma_0/(4e_{\rm SI}D)$. This is an independent sign and
factor-of-two check against Ref.~\cite{HLN1980}.

\begin{figure}[t]
 \includegraphics[width=\columnwidth]{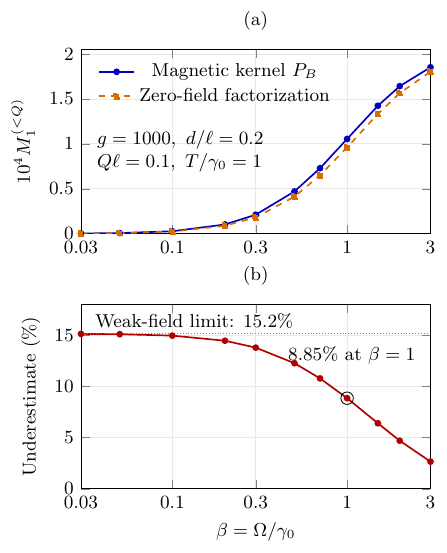}
 \caption{Energy-averaged first-order interference correction in a
 synthetic large-$g$ diffusive regime. (a) Calculation with the magnetic
 noise filter, Eq.~\eqref{eq:MC}, compared with the factorized
 approximation that replaces $\bar F_B$ by $\bar F_0$.
 (b) Relative underestimate produced by that approximation.
 An independent decay rate $\gamma_0$ regularizes long paths.
 The curves describe the perturbative noise correction, not the full
 conductivity or an experimental fit. Parameters and convergence checks
 are given in Supplementary Sec.~S11. Plotting code was prepared with OpenAI Codex assistance}
 \label{fig:magnetic}
\end{figure}

Multiplying a zero-field interacting return probability by $H_B$ misses
the change in the noise filter, already at first order
(Fig.~\ref{fig:magnetic}). For the specified synthetic
$g=1000$, $d/\ell=0.2$, $Q\ell=0.1$ example at
$\Omega/\gamma_0=1$, the low-$q$ correction is
$1.05\times10^{-4}\mathcal A_\sigma$, of which
$4.16\times10^{-6}\mathcal A_\sigma$ is the film-source contribution.
The zero-field factorization underestimates the total correction by
$8.85\%$. These numbers concern the noise correction, not a
percentage change of the full Drude conductance.
Supplementary Sec.~S11 independently verifies
Eq.~\eqref{eq:PB} using a complex Gaussian integration of magnetic
propagators including their gauge phases. The observable is restricted
to $Q\ell,T\tau_{\rm tr},\Omega\tau_{\rm tr},\gamma_0\tau_{\rm tr}\ll1$
and large $g$; classical magnetoresistance, Zeeman effects, and additional
interaction corrections are not included. Small values of $\bar F$
in the dominant time window are useful diagnostics, not a rigorous bound
on all higher-order diagrams. Equation~\eqref{eq:MC} is a first-order
prediction with an independent baseline, not a self-consistent solution
when the modeled noise is the sole source of dephasing.

\section{Illustrative device and numerical checks}
We consider the reported geometry
metal/35-nm AlO$_x$/10-nm Te/15-nm BST/500-$\mu$m STO/metal
\cite{Liao2017}, treating the gates as grounded ideal conductors for their
fluctuations. The two-band Hall fit gives
$(n_t,n_b)=(3.3\times10^{11},4.0\times10^{12})\,\mathrm{cm^{-2}}$ and
$(\mu_t,\mu_b)=(1601,384)\,\mathrm{cm^2/(V\,s)}$.
For one nondegenerate isotropic Dirac cone, internal consistency requires
\begin{align}
 k_F&=\sqrt{4\pi n},\qquad \nu=\frac{k_F}{2\pi\hbar v_F},\nonumber\\
 g&=\frac{\sigma}{e_{\rm SI}^2/h}=\frac{k_FD}{v_F},\qquad
 \ell=\frac{2D}{v_F}.
 \label{eq:Einstein}
\end{align}
Using the illustrative $v_F=4.0\times10^5\,\mathrm{m/s}$ adopted in the
experimental analysis gives $g_t\simeq2.2$, $g_b\simeq6.4$,
$D_t\simeq43$, $D_b\simeq36\,\mathrm{cm^2/s}$, and
$\ell_t\simeq21$, $\ell_b\simeq18$ nm. We reconstruct these from the Hall
inputs and Eq.~\eqref{eq:Einstein}, rather than mixing degeneracy
conventions in a quoted diffusion coefficient (see Supplementary Sec.~S8).

The reference dielectric values are
$(\eps_{\rm Te},\eps_{\rm AlOx},\eps_m',\eps_{\rm STO})=(25,7.3,50,3000)$.
These are illustrative, not measured microwave constants of this device.
Cryogenic oxide measurements and the strong dispersion of STO motivate
testing dielectric sensitivity
\cite{Paghi2025,Viana1994,Davidovikj2017,Sakudo1971}.
We also scan $3^4=81$ combinations described in Supplementary Sec.~S8. This discrete
parameter envelope is not a statistical confidence interval.

Supplementary Sec.~S8 compares sources over $0.01\leq\hbar\omega/k_{\rm B}\leq10$ K
($0.208$--$208$ GHz in ordinary frequency). With the matching choice
$q_{\max}\ell_t=1$, finite-loss roots in the reference stack are of order
$0.18$--$0.24$. The weak-loss derivative is close to these roots, but the
momentum cutoff and finite-time filter produce substantially larger changes.
The cutoff $q\ell=1$ lies at the edge of diffusion theory; varying it is a
model-sensitivity test, not a calculation of the missing ballistic part.
At $\hbar\omega/k_{\rm B}=0.1$ K, reducing $q_{\max}\ell_t$ from 1 to
0.2 changes $\mathcal G_{C_t}^{(0)}$ from approximately 5.49 to 2.97.
Thus several significant figures in a converged quadrature do not imply
comparably accurate material thresholds.

Cryogenic AlO$_x$ measurements underlying the value 7.3 were performed at
3 K and 100 Hz--100 kHz; they do not calibrate the GHz response of this
device. The scan's frequency band is a diagnostic choice, not a sharp
thermal dephasing window.

\subsection{A complete causal forward example}
To illustrate the remaining frequency integral without an experimental
fit, write $w=\hbar\omega/k_{\rm B}$ in kelvin and choose the passive
Debye response
\begin{equation}
 \eps_m^R(w)=30+\frac{20}{1-\ii w/(0.1\,\mathrm K)}.
 \label{eq:Debye}
\end{equation}
This is an illustrative relaxational dielectric, not an inferred BST
spectrum. Its real and imaginary parts are used together in the screened
matrix. At $T=1$ K and $q_{\max}\ell_t=0.5$, integrating
Eq.~\eqref{eq:finiteF} with the Fermi-level Pauli factor yields
$F_m+F_s=1$ at $t\simeq6.86\,\mathrm{K^{-1}}=52.4$ ps,
with $F_m\simeq0.265$ and $F_s\simeq0.735$ (the full curve and checks
are in Supplementary Sec.~S9). These are source-resolved contributions in the
same screened medium; removing the film susceptibility also changes
$F_s$. Consequently, $F_m/t$ cannot be identified with a measured excess
dephasing rate.
The example demonstrates a closed forward calculation within the stated
leading-order model. Its time is not a prediction for the measured sample.

\section{Discussion}
Three limitations matter quantitatively. First, $g_t\simeq2.2$ is not
large, so leading-order diffusive Cooperon theory is not a controlled
precision prediction for this particular sample. Second, realistic BST,
Te, and STO can be anisotropic or dispersive; optical calculations do not
determine the required microwave response \cite{Busselez2023}.
The local effective-medium treatment also omits spatially correlated
surface--bulk puddle screening \cite{Knispel2017}; its use requires
coarse graining over the relevant inhomogeneity scale.
Third, the published transport data do not specify a causal, local film
loss spectrum in the relevant band. The illustrative scan therefore
neither explains nor excludes the observed anomaly. It also does not
exclude tunneling to puddles, hopping, magnetic scattering, or other
interference corrections.

A test of the Coulomb channel would combine the complex dielectric response
at the relevant temperature and gate bias with the measured surface
conductances. Thickness, exterior dielectric load, and gate distance
provide independent control parameters in Eqs.~\eqref{eq:load} and
\eqref{eq:source}. Measured dispersion can then be inserted into
Eq.~\eqref{eq:finiteF}, checked against Eq.~\eqref{eq:KK}, and compared to
the coherence observable using the finite-field kernel above or a
nonperturbative treatment when needed. This construction distinguishes
geometric noise transfer, spectral source dominance, and the dephasing
exponent inferred from transport.

\section{Conclusions}
We have connected film dielectric fluctuations to surface coherence
through a source-resolved screened interaction and the closed-path
Cooperon framework. This construction treats film and electronic noise
within the same screening problem and retains the cancellations for
static and spatially uniform scalar perturbations.

For symmetric, high-conductance surfaces with a fixed-rate Debye film
response, the controlled thin-film limit yields a $T^2\ln(1/T)$
contribution. Its leading-log coefficient peaks at the capacitance
matching condition $2\eps_s/d=K+c_g$, crossing from growth as $d$ to
decay as $1/d$. Closer ideal gates suppress it at fixed material and
electronic parameters; noisy resistive gates need not follow this trend.
The first-order magnetoconductivity calculation establishes a separate
result: retaining the magnetic return factor while using a zero-field
noise filter misses a contribution at the same perturbative order.

The results apply to topological-insulator films and other conducting
sheets separated by a polarizable insulator; topology enters through the
surface spectrum and Cooperon symmetry, not the electrostatic identity.
Quantitative use requires a suitable dielectric spectrum and a controlled
diffusive regime. The finite-field result remains a weak correction to an
independent coherence baseline. Although the fixed-rate benchmark does
not explain the reported sublinear exponent, it identifies thickness and
gate geometry as distinct controls for testing dielectric dephasing
through coherence measurements.

\backmatter
\section*{Statements and Declarations}
\bmhead{AI assistance}
OpenAI tools (Codex and ChatGPT) assisted mathematical derivations,
programming, literature research, figure preparation, and manuscript
drafting. The author retains full responsibility for the content.

\bmhead{Data and code availability}
The numerical data and code supporting this study are available from
the author upon reasonable request. Published experimental inputs are
identified in the cited references.

\bmhead{Author contributions}
Z. YUE conceived the study, directed its development, and led the
interpretation and presentation of the results, including the
manuscript's scientific argument and conclusions.

\bmhead{Funding}
The author acknowledges personal support through the International
Talents Introduction Project of the \emph{Sifang Talents} Gathering Plan of
Hainan Province, China.

\bmhead{Competing interests}
The author declares no competing interests.

\bmhead{Supplementary Material}
The separate Supplementary Material contains detailed derivations, parameter provenance,
and numerical verification of the electrostatic response, dephasing
functional, controlled scaling, and finite-field observable.

\begingroup
\interlinepenalty=10000 
\bibliography{references}
\endgroup
\end{document}